\documentclass{IEEEtran}
\usepackage[T1]{fontenc}
\usepackage{cite}
\usepackage{amsmath,amssymb,amsfonts}
\usepackage[caption=false,font=footnotesize]{subfig}
\usepackage{booktabs}
\usepackage{algorithmic}
\usepackage{graphicx}
\usepackage{textcomp}
\usepackage{threeparttable}
\usepackage{xcolor}
\usepackage{url}
\usepackage[hidelinks]{hyperref}
\usepackage{eso-pic}

\def\BibTeX{{\rm B\kern-.05em{\sc i\kern-.025em b}\kern-.08em
    T\kern-.1667em\lower.7ex\hbox{E}\kern-.125emX}}
\begin{document}
\bstctlcite{IEEEexample:BSTcontrol}

\markboth{Accepted manuscript, IEEE Transactions on Nuclear Science}
{Molina-Delicado \MakeLowercase{\textit{et al.}}: Toward a Central Trigger Processor for the CTAO LST Advanced Camera}
\title{Toward a Central Trigger Processor for the CTAO LST Advanced Camera: Prototype Design and Hardware Validation}

\author{María Molina-Delicado,~\IEEEmembership{Graduate Student Member,~IEEE,}
Alejandro Pérez-Aguilera, Jorge Buces Sáez, Luis Ángel Tejedor Álvarez, Juan Abel Barrio Uña, and Daniel Nieto Castaño for the CTAO-LST Project
\thanks{Manuscript received June 29, 2026; revised November 9, 2026. We acknowledge the Spanish Ministry of Science and Innovation and the Spanish Research State Agency (AEI) through the government budget lines PGE2022/28.06.000X.711.04, 28.06.000X.411.01, and 28.06.000X.711.04 of PGE 2023, 2024, and 2025 funding grant PID2022-138172NB-C42 and grant PDC2023-145839-I00 funded by the Spanish MCIN/AEI/10.13039/501100011033 and by ERDF/EU and NextGenerationEU PRTR, and by the Comunidad de Madrid grant for industrial PhD programmes through grant no.~IND2024~TIC-34250. We also acknowledge the grant ``Tecnologías avanzadas para la exploración del universo y sus componentes'' (PR47/21 TAU), funded by Comunidad de Madrid, by the Recovery, Transformation and Resilience Plan from the Spanish State, and by NextGenerationEU from the European Union through the Recovery and Resilience Facility. The authors gratefully acknowledge the computer resources at Artemisa and the technical support provided by the Instituto de Física Corpuscular, IFIC (CSIC-UV). Artemisa is co-funded by the European Union through the 2014-2020 ERDF Operative Programme of Comunitat Valenciana, project IDIFEDER/2018/048. This work was supported in part by the AMD University Program. The CTAO-LST collaboration acknowledges the funding agencies listed at \protect\url{https://lst.iac.es/collaboration/acknowledgments}.}
\thanks{M. Molina-Delicado, A. Pérez-Aguilera, J. Buces Sáez, L. Á. Tejedor Álvarez, J. A. Barrio Uña and D. Nieto Castaño are with IPARCOS-UCM, EMFTEL Department, Universidad Complutense de Madrid, Madrid, Spain (e-mail: mmolin11@ucm.es).}}

\maketitle
\AddToShipoutPictureBG*{%
  \AtPageLowerLeft{%
    \raisebox{3mm}{\makebox[\paperwidth]{%
      \parbox[b]{\textwidth}{\centering\tiny
        © 2026 IEEE.  Personal use of this material is permitted.  Permission from IEEE must be obtained for all other uses, in any current or future media, including reprinting/republishing this material for advertising or promotional purposes, creating new collective works, for resale or redistribution to servers or lists, or reuse of any copyrighted component of this work in other works.\\
        M. Molina-Delicado, A. Pérez-Aguilera, J. Buces Sáez, L. Á. Tejedor Álvarez,
        J. A. Barrio Uña, and D. Nieto Castaño, ``Toward a Central Trigger Processor
        for the CTAO LST Advanced Camera: Prototype Design and Hardware Validation,''
        \emph{IEEE Transactions on Nuclear Science}, early access, 2026,
        doi: 10.1109/TNS.2026.3753192.\\
        \url{https://ieeexplore.ieee.org/document/11793859}}}}}}
\begin{abstract}
The Advanced Silicon Photomultiplier-based Camera for the Cherenkov Telescope Array Observatory Large-Sized Telescopes adopts a fully digital readout architecture that imposes stringent bandwidth and latency requirements on the Central Trigger Processor board, which must implement real-time camera-level and stereoscopic trigger decisions. This paper presents the design of a prototype covering one third of the camera, conceived as an intermediate validation step towards the full system, together with experimental results from two dedicated testbenches. High-speed optical link performance has been characterized at 10~Gbps under raw, Aurora 64b/66b, and JESD204C protocols, demonstrating bit error rates below~$10^{-13}$ over fiber lengths up to 92~m, which bounds the target distances of the final installation context. A convolutional neural network-based trigger algorithm has been implemented on an AMD Kintex UltraScale field-programmable gate array (FPGA) using a custom high-level synthesis dataflow pipeline, achieving a deterministic latency below 2~microseconds and a sustained throughput compatible with the trigger chain requirements, with a clear scaling path towards the camera-wide throughput target through multi-FPGA segmentation and pixel-level parallelization.
\end{abstract}


\section{Introduction}
\label{sec:Introduction}

The Cherenkov Telescope Array Observatory (CTAO)~\cite{ACHARYA20133} is the next-generation ground-based $\gamma$-ray observatory, designed to study the high-energy universe using arrays of Imaging Atmospheric Cherenkov Telescopes (IACTs). Its northern site is already hosting the first Large-Sized Telescope (LST-1), which is currently producing scientific results~\cite{Abe_2023}. To extend the operational lifetime of the LSTs beyond the expected 15-year lifespan of the current cameras, the collaboration is developing the Advanced silicon photomultiplier (SiPM)-based Camera (AdvCam)~\cite{ARCARO2026171308, heller2025advcamdesigningfuturecameras}, which replaces the existing photomultiplier tube (PMT)-based readout with a fully digital architecture. A complete description of the AdvCam design, together with expected Monte Carlo performance comparisons against the current PMT-based camera, is provided in~\cite{ARCARO2026171308, heller2025advcamdesigningfuturecameras}; the corresponding trigger chain design, including simulated night sky background and Cherenkov shower waveforms and camera-level performance comparisons with the current system, is described in~\cite{burmistrov2025triggerdesignadvcam}.

SiPMs offer roughly twice the photon detection efficiency of PMTs, but over a broader spectral range, which increases the amount of night sky background (NSB) light collected by each pixel. The fully digital architecture compensates for this increased background by enabling more sophisticated trigger algorithms, including real-time machine learning (ML) inference, opening new possibilities for background rejection at low energies. At the heart of this trigger chain sits the Central Trigger Processor board (CTPb), which must receive and process the high-granularity digital trigger stream from the entire camera in real time, implementing both the camera-level (L2) and stereoscopic (L3) trigger decisions~\cite{Pérez-Aguilera_2026, burmistrov2025triggerdesignadvcam}. The demanding data rates and strict latency requirements imposed by the AdvCam make the CTPb one of the most challenging hardware developments within the project (see Section~\ref{subsec:SysReqs}).

This paper presents the design of a 1/3-camera CTPb prototype, conceived as an intermediate validation step towards the full system, together with the experimental results from two dedicated testbenches that validate its key technologies. Specifically, we report on the performance of high-speed optical links evaluated under multiple communication protocols, and on the hardware implementation of a convolutional neural network (CNN)-based trigger algorithm on an AMD Kintex UltraScale FPGA, including latency, throughput, and resource utilization measurements.

\section{System Context and Design Rationale}
\label{sec:SotA}

\begin{figure*}[t]
    \centering
    \includegraphics[width=0.9\textwidth]{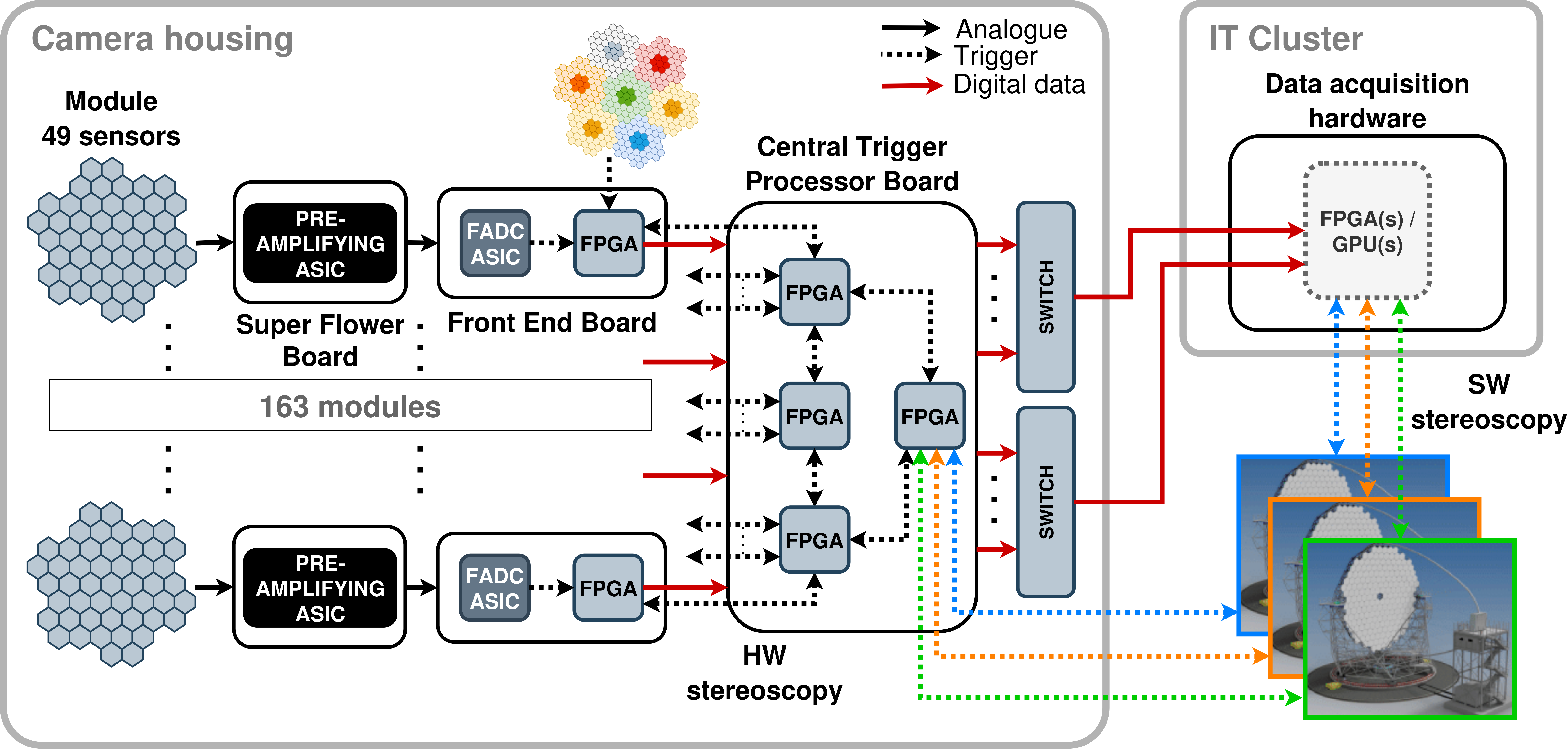}
    \caption{Schematic overview of the full SiPM AdvCam trigger 
    and readout chain, from the 163 FEBs to the Central 
    Trigger Processor board and the data acquisition 
    system~\cite{ARCARO2026171308}.}
    \label{fig:advcam}
\end{figure*}

This section presents the system context in which the CTPb is developed and justifies the technology choices adopted for its design, covering prior digital trigger architectures for IACTs, the candidate high-speed serial link protocols under evaluation, and the machine learning frameworks considered for on-detector inference.

\subsection{Digital Trigger Systems for IACTs}
\label{subsec:IACTs}
Detecting the faint and brief Cherenkov flashes produced by extensive air showers requires fast, sensitive photosensors and a real-time trigger system. The dominant continuous background for these systems is the NSB, caused by diffuse light from stars, galaxies, and atmospheric scattering. The trigger must reject NSB fluctuations while retaining extensive air showers, which can be initiated by both gamma rays and charged cosmic rays (primarily protons) impinging on the atmosphere. In current LST and Medium-Sized Telescope (MST) cameras, the readout is based on fast analog ring memories~\cite{10.1117/12.2560018, BRADASCIO2024169318}, which buffer the analog signals from each pixel for a few microseconds before digitization. This imposes a hard constraint on the trigger decision time, forcing the use of simple algorithms. Two main trigger families have been developed for this purpose: analog sum-trigger schemes, used in LST-1~\cite{Barrio_2015, Gascon_2016} and MAGIC~\cite{5341435}, which sum the analog signals from compact pixel regions and compare the result against a threshold; and digital trigger schemes, used in NectarCAM~\cite{BRADASCIO2023168398} and HESS~\cite{FUNK2004285}, which count the number of pixels above a threshold in predefined regions. While the sum-trigger provides better sensitivity to low-energy showers and the digital trigger offers greater topological flexibility, both approaches are fundamentally limited by the analog memory architecture to simple, fixed threshold-based decisions. Stereo trigger coincidences between telescopes provide an additional layer of background rejection~\cite{TEJEDOR2022166058}, but the discriminating power at the camera level remains constrained by the simplicity of the underlying algorithms. A further limitation of this paradigm is that the trigger and data acquisition paths are physically separate, which complicates the cross-calibration between Monte Carlo simulations and real data: in LST-1, for instance, an accurate correspondence between the trigger discriminator threshold and the equivalent charge in photoelectrons is still not firmly established.

The AdvCam breaks with this paradigm by adopting a fully digital readout architecture based on SiPM technology. The concept of a fully digital camera for CTAO was first demonstrated by FlashCAM~\cite{FlashCAM, WERNER201731} for the Medium-Sized Telescopes, which operates at 250~MS/s with 1764 photomultiplier sensors and without ML-based trigger algorithms, and by DigiCam~\cite{Heller2017An}, the fully digital readout and trigger system of the SST-1M camera for the Small-Sized Telescopes, which similarly digitizes the SiPM signals continuously at 250~MHz and applies pattern-matching trigger algorithms without ML-based inference. While these approaches are well suited to the energy range of MSTs and SSTs, the LSTs target lower gamma-ray energies, where the shorter and fainter Cherenkov pulses require a higher sampling rate than that used in FlashCAM and DigiCam to achieve adequate pulse shape reconstruction, together with SiPM-based sensors for improved photon detection efficiency. The AdvCam addresses these requirements by digitizing each pixel signal at 1~GHz and transmitting it continuously to the CTPb via high-speed optical links~\cite{ARCARO2026171308, heller2025advcamdesigningfuturecameras} as illustrated in Fig.~\ref{fig:advcam}. This eliminates the analog memory bottleneck and opens the door to significantly more sophisticated trigger algorithms. The CTPb is the hardware element that makes this evolution possible: by concentrating the full-camera trigger stream and providing the necessary computational resources, it enables the deployment of advanced discrimination algorithms at the camera level, directly within the trigger chain~\cite{Pérez-Aguilera_2026, burmistrov2025triggerdesignadvcam}.

\subsection{High-Speed Serial Links in Trigger Electronics}
\label{subsec:HighSpeedLinks}
High-speed optical links are a cornerstone of modern trigger and readout electronics in particle physics experiments. Systems such as ATLAS FELIX~\cite{Anderson2015FELIX, 9060037} and the CMS Level-1 trigger upgrade~\cite{Williams2024System} rely on multi-gigabit optical links to transfer trigger primitives and detector data between front-end electronics and back-end processing FPGAs, combining high bandwidth with deterministic latency. The lpGBT protocol~\cite{Moreira2025lpGBT} has become a widely adopted standard in Large Hadron Collider (LHC) experiments for this purpose, offering asymmetric bidirectional links with uplink rates of up to 10.24~Gbps and a fixed downlink of 2.56~Gbps, integrating timing and control within the same interface.

The CTPb presents a distinctive set of requirements within this landscape. It must simultaneously receive 163 optical links at 10~Gbps, aggregating a total incoming bandwidth of 1.63~Tbps into a compact multi-FPGA board using commercial high-density transceivers. To identify the optimal serial protocol for this architecture, several candidates are being evaluated over the GTH transceivers of the AMD Kintex UltraScale XCKU115, each presenting a distinct trade-off between latency determinism and implementation complexity. JESD204C offers proven deterministic latency in physics instrumentation~\cite{Giordano2016A} and is already used in the AdvCam front-end boards for ADC-to-FPGA data transfer at comparable rates~\cite{Marini2025FPGA-Based}, though it was originally designed for ADC/DAC interfaces rather than general-purpose inter-FPGA communication. Aurora 64b/66b, by contrast, offers a simpler, more general-purpose implementation and has seen use in command distribution applications in large-scale physics experiments~\cite{Zeng2024FPGA}, but lacks the inherent deterministic latency of protocols such as lpGBT. While raw pseudo-random bit sequence (PRBS) serves as the baseline for link characterization, the lpGBT protocol remains a candidate for future evaluation phases. The relative merits of these candidates for the CTPb are evaluated experimentally in Section~\ref{subsec:ProtocolTradeOff}.

\subsection{Sub-nanosecond Synchronization}
\label{subsec:SubNsSync}
Beyond data transport, precise time synchronization across distributed trigger nodes is an additional requirement in telescope arrays such as CTAO, where stereoscopic triggering demands sub-nanosecond alignment between telescopes. Specifically, CTAO targets sub-2-ns image timestamp accuracy across cameras array-wide, to support the offline rejection of charged cosmic rays. This requirement is not specific to the CTPb: the AdvCam FEBs themselves rely on White Rabbit (WR) synchronization to achieve sub-nanosecond timing accuracy~\cite{ARCARO2026171308}, and are expected to contribute a substantially finer share of this budget than the CTPb; the CTPb, which implements the WR core responsible for camera-level timestamping, is therefore expected to bear the majority of the remaining system-level timing budget, though its specific allocation has not yet been formally defined. The WR protocol~\cite{Lipinski2011, WRPC} provides this capability over standard optical links, and dedicated expansion boards integrating the required hardware have been demonstrated in similar instrumentation contexts~\cite{Real2023}.

\subsection{Machine Learning in Real-Time Trigger Systems}
\label{subsec:MLforTrigger}
Machine learning inference on FPGAs has become an established technique in particle physics trigger systems, supported by several dedicated high-level synthesis (HLS) frameworks. The hls4ml framework~\cite{Duarte2018Fast, Aarrestad2021Fast} is the most widely adopted of these, translating trained neural network models into FPGA firmware through a fully on-chip, low-latency design philosophy, and has been applied to a wide range of Level-1 trigger applications in LHC experiments, including jet substructure classification~\cite{Duarte2018Fast} and muon momentum estimation~\cite{Diotalevi2021Deep}, as well as to a broader set of scientific domains beyond collider physics~\cite{Schulte2025hls4ml}, achieving typical inference latencies in the range of 100~ns to a few microseconds. Alternative HLS-based frameworks target different trade-offs: SLAC Neural Network Library (SNL), developed for the Linac Coherent Light Source (LCLS) photon science application, has been shown to produce more resource-efficient designs at comparable latency in direct comparisons with hls4ml~\cite{Jia2024Analysis}, while FINN, from AMD/Xilinx, follows a similar on-chip translation flow but is tailored to quantized neural network deployment on Xilinx devices~\cite{Campos2024End-to-end}. A common limitation across these tools, and hls4ml in particular, is that their fully on-chip design approach constrains the size and architectural complexity of models that can be readily supported, with layer-type coverage historically expanding incrementally through community contributions rather than covering arbitrary custom operations natively~\cite{Aarrestad2021Fast, Schulte2025hls4ml}.

These frameworks have enabled the deployment of increasingly complex models directly within trigger chains across high-energy physics, and IACTs are no exception. In this context, ML-based algorithms (and specifically CNNs) have demonstrated strong performance for offline gamma/hadron separation and event reconstruction, consistently outperforming classical Hillas-based methods~\cite{Shilon2018Application, Spencer2021Deep, Miener2021IACT}, including recent applications to real LST-1 data~\cite{Lacave:2025msr} and waveform-level analysis~\cite{Miener:2025voi}. More recently, efforts have focused on deploying those algorithms directly within the trigger chain. Binary CNNs have been explored for on-site gamma/hadron separation on FPGAs~\cite{Buschjager2021OnSite}, and fast ML triggers have been evaluated for neutrino telescope applications~\cite{Capel2023Evaluation}. In the context of the CTPb specifically, a first attempt translated a small CTLearn~\cite{miener_2025_15065761} model (approximately 2000 parameters, operating on 5-frame data cubes) into synthesizable firmware using hls4ml. The best latency achieved on Vivado simulation, while meeting the available timing and resource constraints, was 5.2~$\mu$s~\cite{Pérez-Aguilera_2026}, equivalent to a throughput of 1.1~Gbps and insufficient for the trigger chain requirements.

That attempt also revealed a fundamental incompatibility: hls4ml does not support custom layer types, and the hexagonal geometry of the AdvCam focal plane requires a dedicated NeighborGather layer to perform spatially correct convolutions on the non-Cartesian pixel lattice. Standard CNN implementations assume rectangular grids and cannot preserve the native hexagonal connectivity without introducing geometric distortions~\cite{Shilon2018Application, Spencer2021Deep, NietoCastao:2019mzp}. This limitation motivates the custom HLS implementation presented in this work, which handles the hexagonal geometry natively and bypasses the constraints of general-purpose synthesis frameworks.

\section{CTPb Architecture and Prototype Design}
\label{sec:CTPbArchitecture}
This section describes the architecture of the CTPb and the design of the 1/3-camera prototype developed as an intermediate validation step. We first establish the quantitative requirements imposed by the AdvCam, which serve as the primary design constraints throughout. We then present the final four-FPGA CTPb architecture before detailing the prototype design and its subsystems.

\subsection{System Requirements}
\label{subsec:SysReqs}

\begin{figure}[t]
    \centering
    \subfloat[Simulated Cherenkov shower event.]{%
        \includegraphics[width=\columnwidth]{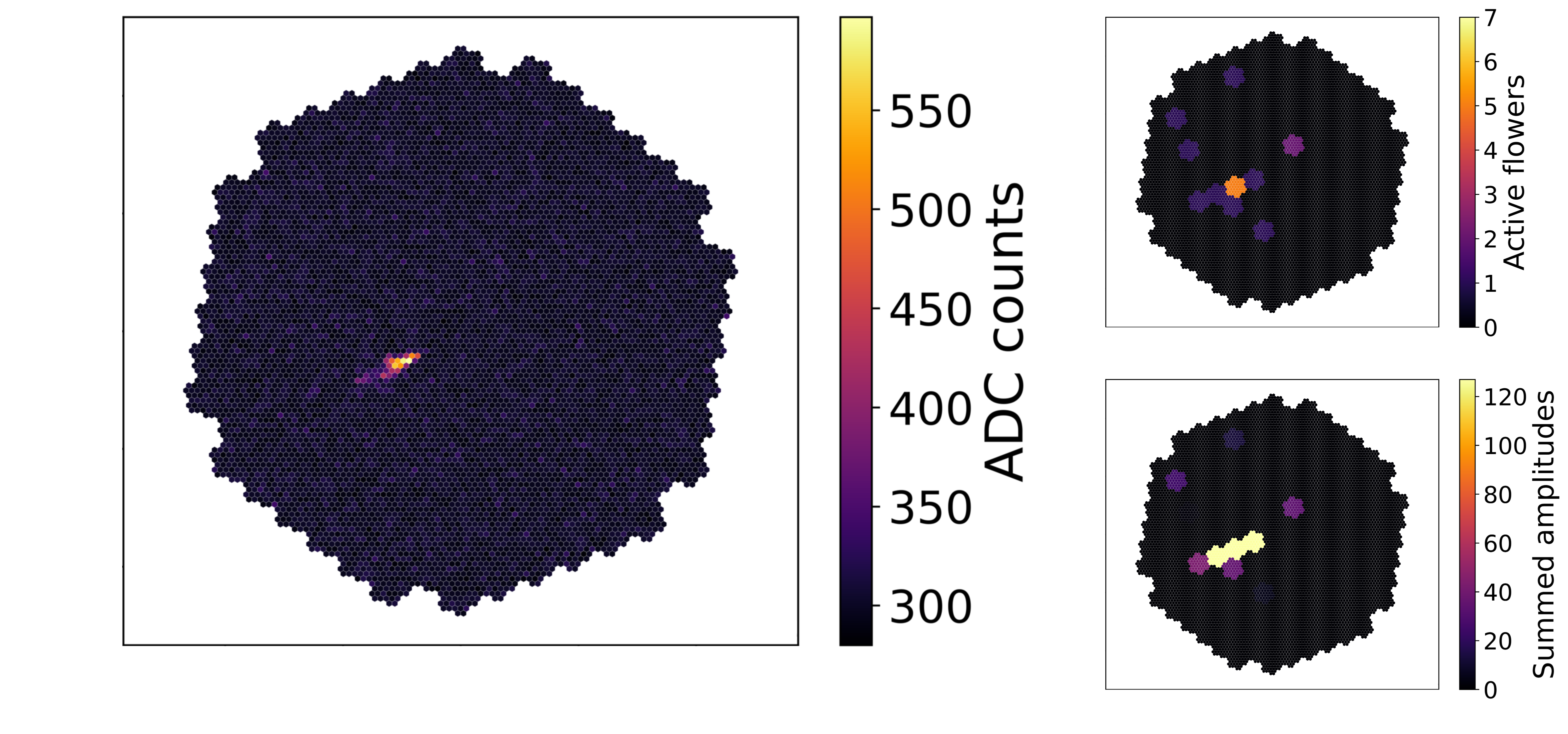}%
        \label{fig:signal_representation_signal}}
    \\[1ex]
    \subfloat[Simulated NSB-only event.]{%
        \includegraphics[width=\columnwidth]{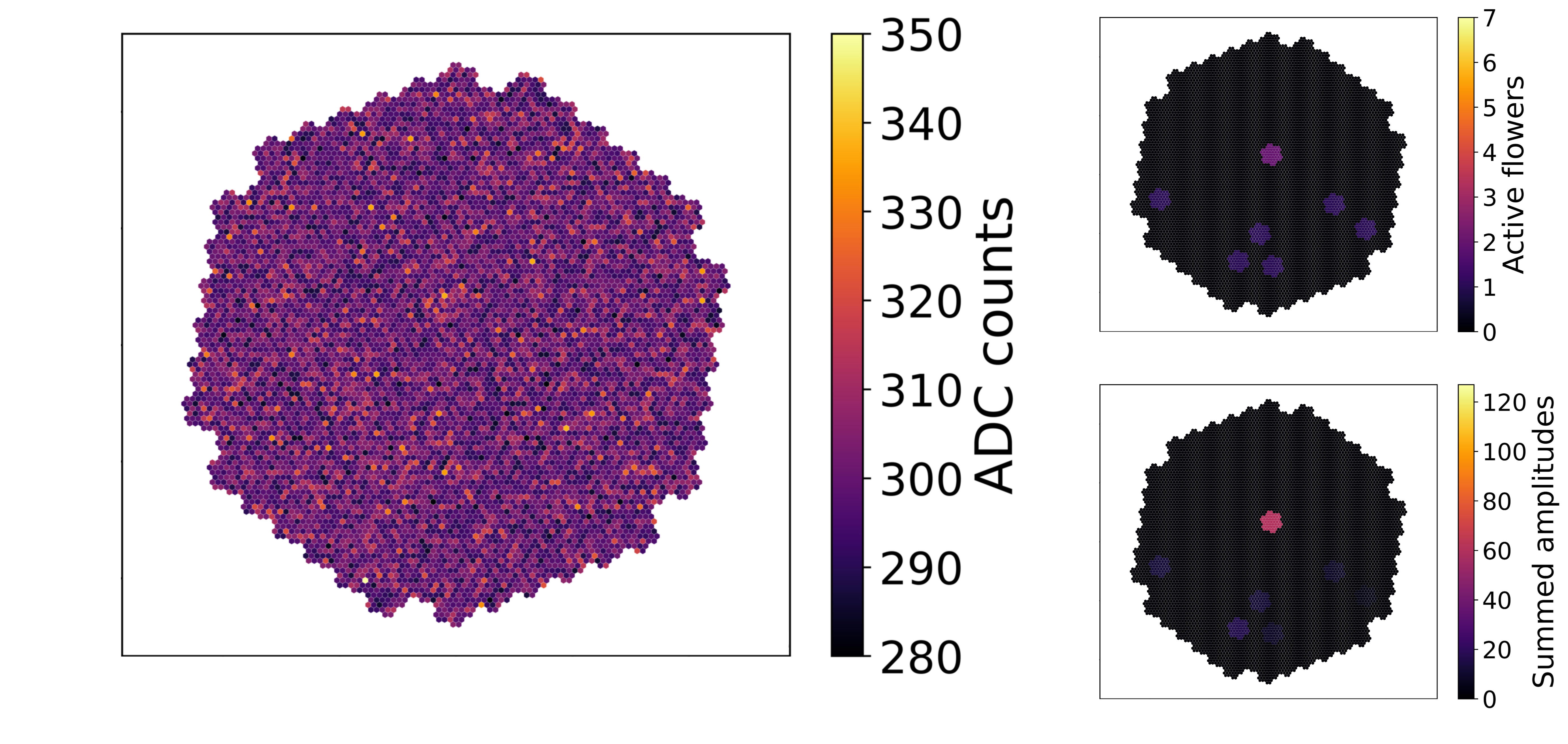}%
        \label{fig:signal_representation_nsb}}
    \caption{Simulated AdvCam camera frames (left, in each panel) and the corresponding amplitude-aware representation used as CNN input (right, in each panel), encoding, per FEB, the number of triggered flowers out of the seven within it (top right) and the summed amplitude of those triggered flowers (bottom right), for a genuine Cherenkov shower event (a) and an NSB-only event (b).}
    \label{fig:signal_representation}
\end{figure}

The AdvCam focal plane comprises 7987 SiPM pixels organized into 1141 seven-pixel flowers and 163 Front-End Boards (FEBs) of 49 channels each~\cite{ARCARO2026171308, heller2025advcamdesigningfuturecameras}, as illustrated in Fig.~\ref{fig:camera_sectors}. Each FEB digitizes the SiPM signals at 1~GHz and transmits a continuous L1 trigger stream to the CTPb via a dedicated 10~Gbps optical link~\cite{Pérez-Aguilera_2026, burmistrov2025triggerdesignadvcam}. In the baseline representation, each link carries a binary hit map of the seven flowers handled by the corresponding FEB, yielding 1141~bits of trigger information per nanosecond at the CTPb input. Across all 163 links, the total incoming bandwidth amounts to 1.63~Tbps. The fully digital architecture also supports richer amplitude-aware encodings that retain partial amplitude information within the same per-link bandwidth constraint, providing enhanced discriminating power for CNN-based trigger algorithms compared to the binary representation, as further described in Section~\ref{sec:Testbenches}.

Fig.~\ref{fig:signal_representation} illustrates this amplitude-aware representation for simulated Cherenkov shower and NSB-only events, showing, per FEB, the number of triggered flowers and the summed amplitude of those flowers, in contrast to the raw per-pixel waveform from which they are derived. The temporal evolution of the shower is captured by encoding these two features over ten consecutive 1~ns time slices, yielding the $C_{\text{IN}}=20$ input channels used by the CNN-based trigger algorithm described in Section~\ref{sec:Testbenches}.

The L2 trigger must reduce this stream to a manageable output rate of 1.9~MHz, driven by the expected suppression factor of approximately 50 provided by the time and topological stereoscopic trigger under development, bringing the NSB-induced rate down to the $\sim$40--50~kHz level manageable by the data acquisition system~\cite{burmistrov2025triggerdesignadvcam, Buces2026MLTrigger}, while retaining as many genuine cosmic-ray events as possible. This imposes strict requirements on both latency and throughput: the trigger decision must be produced with deterministic, fixed latency to avoid dead-time, and the processing throughput must be sufficient to sustain the full 1~GHz input rate. For CNN-based algorithms, which cannot operate at 1~GHz on current hardware, a minimum throughput of 20~MHz has been identified as the essential target, determined by the temporal depth of the convolutional input window and the need to ensure reliable event capture within the trigger chain.

The 163 incoming optical links require 163 high-speed serial transceivers, which exceed the capacity of a single FPGA. This constraint directly motivates the multi-FPGA architecture of the CTPb, described in the following section.

\subsection{CTPb Architecture}
\label{subsec:Architecture}

\begin{figure}[t]
    \centering
    \includegraphics[width=0.8\columnwidth]{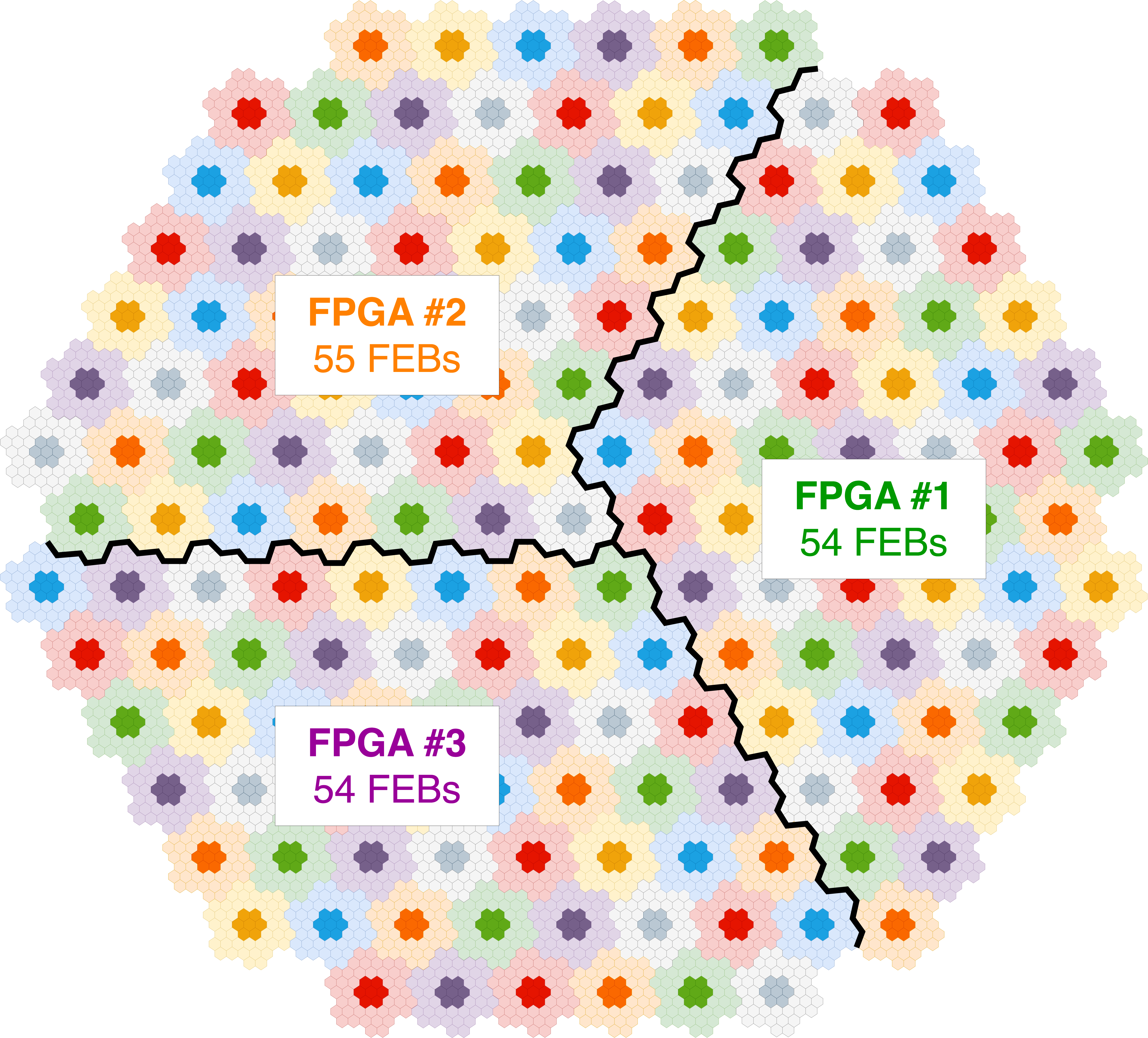}
    \caption{Division of the AdvCam focal plane into three 
    sectors, each assigned to one input FPGA in the final multi-FPGA CTPb architecture. 
    The 163 FEBs are distributed across the three sectors, 
    comprising 54--55 FEBs each. The prototype presented in this work covers one of these three sectors.}
    \label{fig:camera_sectors}
\end{figure}

\begin{figure}[t]
    \centering
    \includegraphics[width=1\columnwidth]{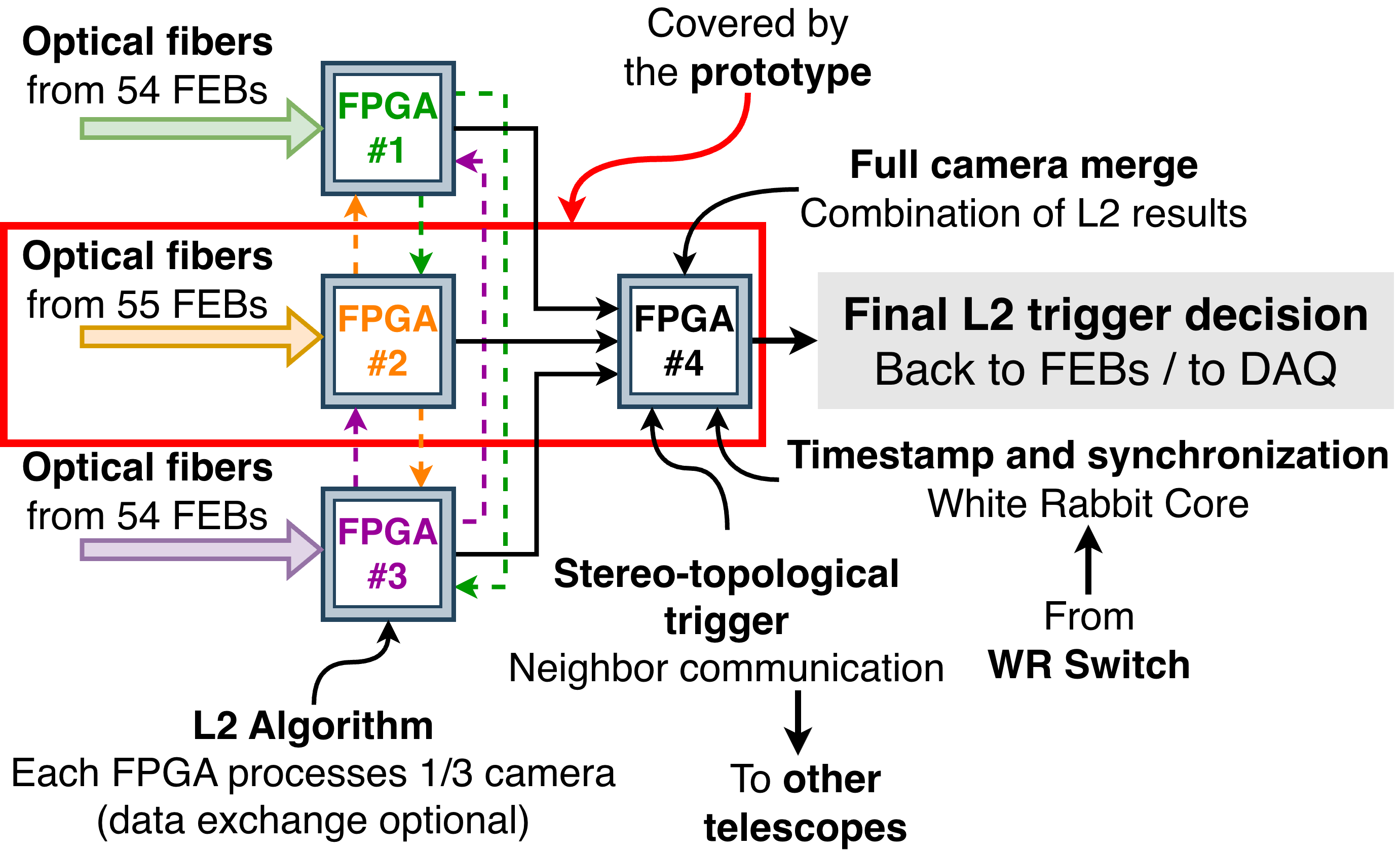}
    \caption{Simplified block diagram of the full four-FPGA CTPb architecture.}
    \label{fig:ctpb_schematic}
\end{figure}

The full CTPb houses four AMD Kintex UltraScale FPGAs, as shown in Fig.~\ref{fig:ctpb_schematic}. This distributed, multi-FPGA architecture follows directly from the transceiver count required to receive all 163 optical links: higher-transceiver-count families such as AMD Versal Premium would accommodate this count within a single device, but were discarded due to their substantially higher cost and hardened features unused in this application, in favor of a well-understood, cost-effective device family already used elsewhere in the project, including the AdvCam Front-End Board FPGA~\cite{ARCARO2026171308}. Three input FPGAs receive the L1 trigger streams from the 163 FEBs, each processing approximately one third of the camera (54--55 FEBs per sector, as illustrated in Fig.~\ref{fig:camera_sectors}), and execute the L2 trigger algorithm in parallel~\cite{Pérez-Aguilera_2026, 
burmistrov2025triggerdesignadvcam}.

A fourth FPGA hosts the WR timing node and distributes a common clock and pulse-per-second (PPS) reference to the three input FPGAs, providing all four devices with a shared time base. Each input FPGA uses this reference to locally timestamp its L2 result as it is generated, allowing the concentrator FPGA to correctly identify and combine the three partial results corresponding to the same camera-wide event. Once merged, the concentrator FPGA assigns a global timestamp to the combined L2 decision, which is used to implement the stereoscopic L3 trigger through time and geometric coincidences with neighboring telescopes, and is subsequently attached to the final trigger decision returned to the FEBs~\cite{Pérez-Aguilera_2026}. As illustrated in Fig.~\ref{fig:ctpb_schematic}, the work presented in this paper focuses on the design and validation of a prototype covering one input FPGA and the concentrator FPGA, as described in the following sections.

\subsection{Prototype Design}
\label{subsec:ProtoDesign}

The full CTPb design, housing four FPGAs and a complete set of high-speed optical interfaces, represents a significant hardware challenge in terms of printed circuit board (PCB) complexity and power distribution. To mitigate risk before committing to the final design, a 1/3-camera prototype has been developed as an intermediate validation step. Since the final CTPb assigns an independent processing FPGA to each camera sector, successful validation of this prototype provides strong evidence for the scalability of the complete system.

\begin{figure*}[t]
    \centering
    \includegraphics[width=\textwidth]{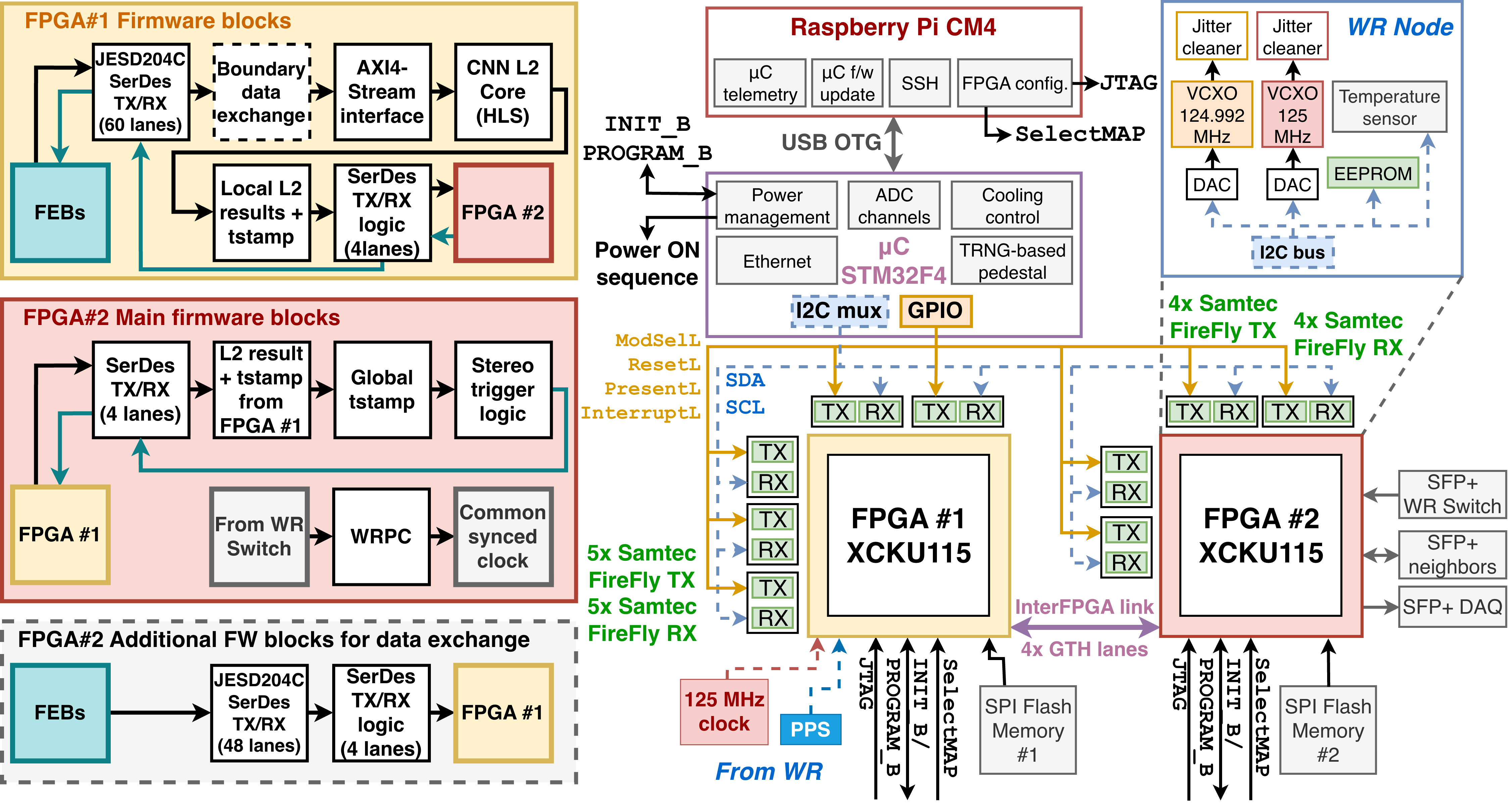}
    \caption{Block diagram of the 1/3-camera CTPb prototype, including the main firmware blocks implemented in each FPGA. FPGA\#1 receives L1 data from up to 60 FEBs and executes the L2 trigger algorithm. FPGA\#2 hosts the White Rabbit timing node and the stereoscopic trigger logic, and an additional FireFly interface for up to 48 FEBs replicates the parallel input stage of the final system. Both FPGAs are interconnected via four GTH lanes and managed by a Raspberry Pi CM4 and an STM32F4 microcontroller.}
    \label{fig:overview}
\end{figure*}

The prototype is built around two AMD Kintex UltraScale XCKU115 FPGAs, as shown in Fig.~\ref{fig:overview}. FPGA\#1 receives the incoming L1 data streams, executes the L2 trigger algorithm, and locally timestamps its result, while FPGA\#2 hosts the WR timing node, assigns a global timestamp to the received result, and implements the stereoscopic trigger logic, described in detail in Section~\ref{subsec:WRNode}. The XCKU115 was selected for both functions, consistent with the device family choice discussed in Section~\ref{subsec:Architecture}, due to its high GTH transceiver count and sufficient logic resources to accommodate CNN-based inference.

High-speed data reception on FPGA\#1 is handled by five Samtec FireFly ECUO-X12 RX modules, providing up to 60 optical links to the FEBs at 10~Gbps per channel, together with five TX modules to return the trigger decision signal. When FPGA\#2's additional FireFly interface is active, FPGA\#1 exchanges boundary pixel data with FPGA\#2 before executing the L2 trigger algorithm; the resulting L2 decision is then locally timestamped using the WR reference before being forwarded to FPGA\#2 over the inter-FPGA link. FPGA\#2 additionally hosts four FireFly RX and four TX modules, enabling reception of L1 data from up to 48 further FEBs and replicating the input stage of the final CTPb architecture; this additional path also exercises the boundary pixel exchange with FPGA\#1 in the opposite direction. Upon receiving the timestamped L2 result from FPGA\#1, FPGA\#2 assigns it a global timestamp, used both for stereoscopic coincidence checks with neighboring telescopes and for the final trigger decision returned to the FEBs. This configuration allows the prototype to validate parallel L1 reception across two FPGAs, optional bidirectional boundary pixel exchange, and the local-to-global timestamping chain required in the full system. The two FPGAs are interconnected via four GTH lanes operating at up to 16~Gbps each, yielding a total aggregate bandwidth of 64~Gbps, sufficient to sustain the 1.9~MHz L2 output rate with ample margin for boundary data exchange and stereoscopic trigger primitives. Three SFP+ ports on FPGA\#2 provide dedicated connections to the WR switch, the data acquisition system, and a stereoscopic trigger link to a second prototype unit acting as a neighboring telescope. The final CTPb design will incorporate three dedicated SFP+ ports for stereoscopic trigger communication with the three neighboring telescopes.

Both FPGAs are connected in a joint test action group (JTAG) daisy chain, enabling direct debugging access via USB cable. In addition, two independent configuration modes are supported for each FPGA. In autonomous boot mode, the FPGA loads its bitstream directly from a dedicated quad serial peripheral interface (QSPI) flash memory at power-on, without any external intervention. In remote programming mode, the Raspberry Pi Compute Module 4 (CM4) drives the Slave SelectMAP interface to load bitstreams over a shared parallel data bus with individual chip-select lines per device; a field-effect transistor (FET) switch physically isolates the Flash lines during this mode to prevent bus contention. The CM4 can also update the contents of the QSPI flash memories directly, allowing remote firmware deployment without requiring physical access to the board. The control and monitoring subsystem built around the CM4 and an STM32F407ZGT6 microcontroller (shortened to STM32F4 hereafter) is described in detail in Section~\ref{subsec:control}.

\subsection{Control and Monitoring Subsystem}
\label{subsec:control}

The Raspberry Pi Compute Module 4 acts as the system master, mounted directly on the board via its dedicated connector, with custom PCB traces routing the SelectMAP, JTAG, and GPIO signals to both FPGAs. It runs Raspberry Pi OS Lite, a headless Linux distribution providing SSH-based remote access over the local network. The CM4 is responsible for loading the FPGA bitstreams through the Slave SelectMAP interface, driving a shared parallel data bus with individual chip-select lines for each device~\cite{AMD_UG570}. This control and monitoring functionality was deliberately kept external to the FPGAs rather than integrated into a SoC-class device, so that the SelectMAP-based recovery mechanism and power-on sequencing, described below, remain fully independent of the FPGA's own configuration state and immune to common-mode failures shared between an integrated processor and its host FPGA.

The STM32F4 (144-pin LQFP package, 114 usable GPIOs) acts as the board management controller, handling all low-level monitoring and control functions. It manages the ten FireFly modules via a multiplexed I2C bus for diagnostic readout, and controls the per-module GPIO signals (ModSelL, ResetL, PresentL, and InterruptL) directly through its available GPIO pins, eliminating the need for external I/O expanders. On the power side, the STM32F4 sequences the voltage regulators in the correct order during startup, monitors the \texttt{PGOOD} signals of each rail, and keeps \texttt{PROGRAM\_B} asserted until all supplies have stabilized. It also supervises board temperature at critical locations such as the FPGAs and FireFly modules, adjusting cooling fan speed accordingly. Finally, the STM32F4 exploits its internal True Random Number Generator (TRNG) to produce a randomized pedestal trigger signal for camera calibration, driven by the microcontroller's internal timers.

The CM4 and the STM32F4 communicate via a USB OTG interface, through which the CM4 accesses the microcontroller as a virtual serial port. This allows the CM4 to send control commands, retrieve telemetry data, and update the STM32F4 firmware remotely from Linux without requiring physical access to the board.

\subsection{Power Distribution and Sequencing}
\label{subsec:power}

\begin{figure}[t]
    \centering
    \includegraphics[width=1\columnwidth]{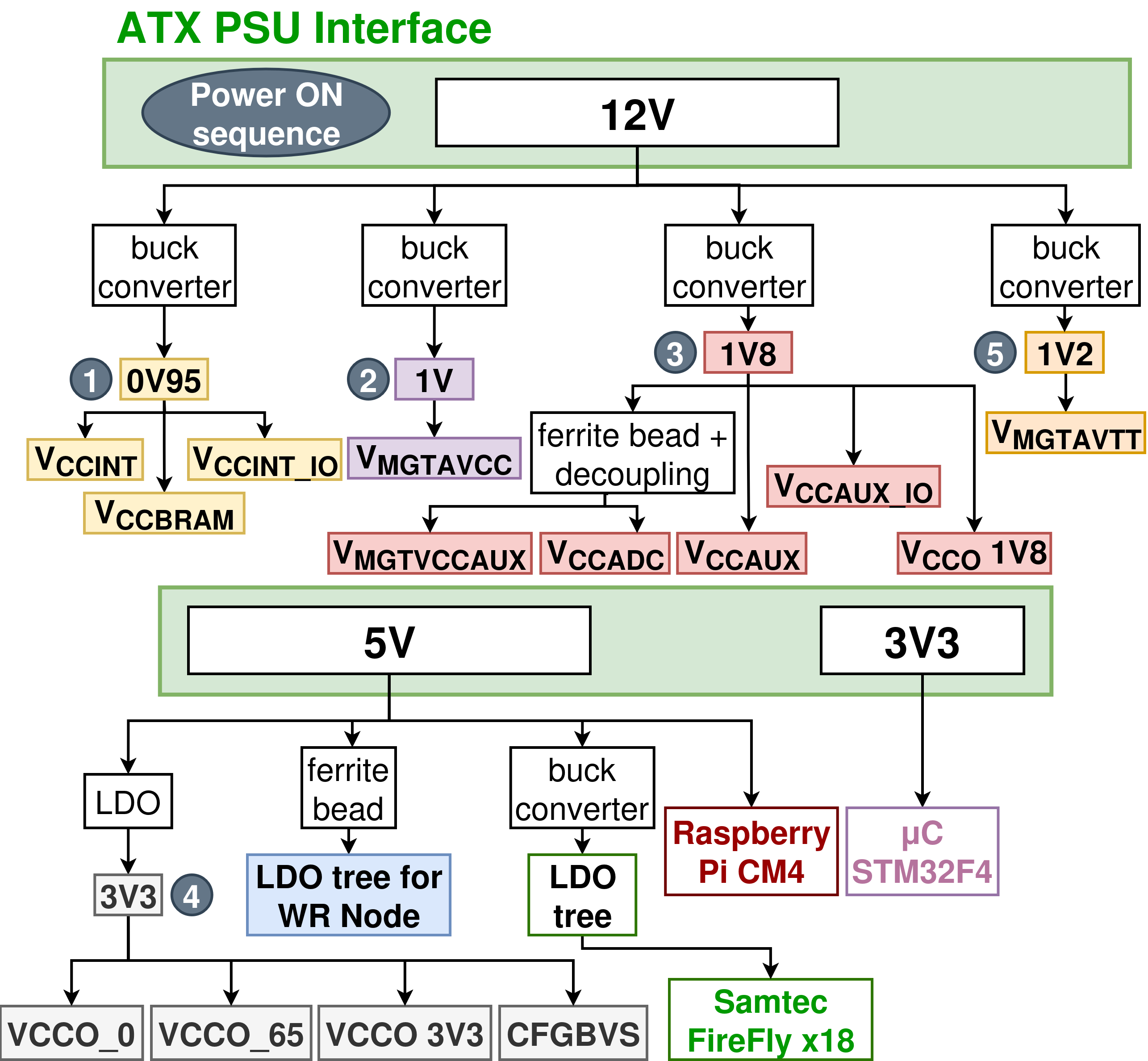}
    \caption{Power distribution tree of the 1/3-camera CTPb prototype. The 12~V ATX rail feeds high-current buck converters for the core (0.95~V), transceiver (1~V, 1.2~V), and auxiliary (1.8~V) FPGA supply voltages. The 5~V rail supplies the I/O and configuration rails (3.3~V), the ultra-low-noise LDO tree for the WR node, and an isolated buck and LDO tree for the FireFly modules. The 3.3~V rail directly powers the STM32F4 microcontroller, while the CM4 is supplied from the 5~V rail.}
    \label{fig:power}
\end{figure}

Power is supplied through a standard Advanced Technology eXtended (ATX) interface, which provides three input rails at 12~V, 5~V, and 3.3~V. The 12~V rail feeds a set of high-current multiphase buck converters that generate the core, transceiver, and auxiliary FPGA supply voltages. The 5~V rail supplies the I/O and configuration rails via a low-noise low-dropout regulator (LDO), and feeds the ultra-low-noise LDO tree dedicated to the WR node through an isolated supply branch to minimize switching noise coupling into the precision oscillator subsystem. To avoid noise coupling from the digital control logic into the high-speed optical interfaces, the FireFly modules are powered from a dedicated branch of the 5~V rail, stepped down to approximately 3.8~V via a buck converter and then regulated to 3.3~V through an LDO tree, isolating them from the CM4 and STM32F4 supplies. The 3.3~V rail powers the STM32F4 microcontroller directly, while the CM4 is supplied from the 5~V rail. To maximize fault isolation and simplify the power-on sequencing, the high-current rails (0.95~V, 1~V, and 1.2~V) are implemented with independent regulators per FPGA, while the shared auxiliary rails (1.8~V, 3.3~V) use common converters sized for the aggregate load. The full power distribution tree is shown in Fig.~\ref{fig:power}.

The power-on sequence is managed by the STM32F4, which activates the voltage regulators in the order required by the XCKU115: the core and transceiver supply rails first, followed by the auxiliary rails, and finally the I/O and MGT termination rails~\cite{AMD_UG583, AMD_DS892}. Each rail is required to rise monotonically to 95\% of its nominal value within 40--50~ms. The STM32F4 monitors the PGOOD signals of each regulator and holds \texttt{PROGRAM\_B} low until all supplies have stabilized, preventing the FPGAs from initiating configuration under unsafe voltage conditions~\cite{AMD_UG570, AMD_UG583}. No formal power budget has been defined for the prototype; standard ATX supplies provide well over 500~W, leaving ample electrical headroom, so the practical constraint tracked is thermal. Worst-case power consumption was estimated with the AMD Xilinx Power Estimator (XPE) tool, assuming 80\% resource utilization (informed by the firmware blocks anticipated per FPGA, Fig.~\ref{fig:overview}), all GTH lanes active, and the tool's default 12.5\% toggle rate, yielding 81.2~W for FPGA\#1 and 77.8~W for FPGA\#2 (159~W total), with the core supply rail accounting for over 75\% of the total. Including an estimated 33~W from the 18 FireFly modules~\cite{Samtec_ECUO}, the total board power budget reaches approximately 192~W. Assuming a conservative 50~$^\circ$C ambient temperature, a medium-profile heatsink, and 500~LFM airflow, XPE reports a thermal margin of 6.7~$^\circ$C (4.4~W) to the maximum junction temperature under this worst-case scenario, which will inform the sizing of the board's final cooling solution.

\subsection{White Rabbit Timing Node}
\label{subsec:WRNode}

FPGA\#2's White Rabbit timing node~\cite{Lipinski2011, WRPC} relies on a Digital Dual-Mixer Time Difference (DDMTD) phase detector running on the FPGA, which requires two precision reference clocks at 125~MHz and 124.992~MHz~\cite{Moreira2010}. These signals are generated by a dedicated oscillator subsystem comprising two voltage-controlled crystal oscillators (VCXOs), each fine-tuned via a 16-bit DAC controlled by the White Rabbit Precision Time Protocol (PTP) Core (WRPC)~\cite{WRPC} over an I2C bus. The recovery loop closes as follows: the WRPC compares, via the DDMTD, the phase of the local VCXO-generated clocks against the network reference recovered from the WR switch over the dedicated SFP+ link, and adjusts the DAC output voltage accordingly to steer the VCXO frequency and phase until it locks to the network reference. A jitter cleaner conditions the resulting output clocks before they are fed to the FPGA.

To minimize phase noise coupling from the digital supply rails, the oscillator subsystem is powered by a dedicated ultra-low-noise LDO tree, isolated from the main power distribution network. Additional hardware includes an EEPROM for WR configuration storage, a temperature sensor that also serves as MAC address provider, and an SFP+ port for connection to the WR switch. Once locked, FPGA\#2 distributes the clean 125~MHz clock and the pulse-per-second (PPS) signal to FPGA\#1 over dedicated clock-capable I/O lines; on FPGA\#1, this incoming clock is further conditioned through an on-chip mixed-mode clock manager (MMCM) before being used as the reference for its GTH transceivers and local timestamp generation. No WR synchronization performance results are available for this design; this capability will be validated once the system demonstrator described in Section~\ref{subsec:Demonstrator} is complete.

\section{Validation Testbenches}
\label{sec:Testbenches}

Prior to fabricating the 1/3-camera prototype, two dedicated testbenches were developed to validate the key technologies of the CTPb design: the FastTXRX board, a custom PCB for high-speed optical link characterization, and an Alinx AXKU040 evaluation board for CNN-based L2 trigger inference. Each testbench validates its respective technology in isolation and at a reduced scale compared to the full prototype: the FastTXRX board characterizes the link technology itself using 12 GTH transceivers, rather than replicating the 60-link scale of prototype FPGA\#1, while the AXKU040 evaluates the CNN core independently of live optical reception. A third setup combining both into a system-level demonstrator is currently under development to validate the full data path from optical link reception through L2 processing to trigger output.

In terms of the firmware blocks illustrated in Fig.~\ref{fig:overview}, the FastTXRX testbench validates the SerDes transmit/receive logic of FPGA\#1's optical link reception path, while the AXKU040 testbench validates the CNN L2 core and its AXI4-Stream interface. The system demonstrator will additionally validate WR synchronization together with timestamp generation, as well as boundary pixel exchange and stereoscopic data flows over an SFP+ link between two boards, as described in Sections~\ref{subsec:Demonstrator} and~\ref{subsec:PrototypeStatus}, all prior to prototype fabrication.

\subsection{High-Speed Link Testbench}
\label{subsec:FastTXRX}

\begin{figure}[t]
    \centering
    \includegraphics[width=0.8\columnwidth]{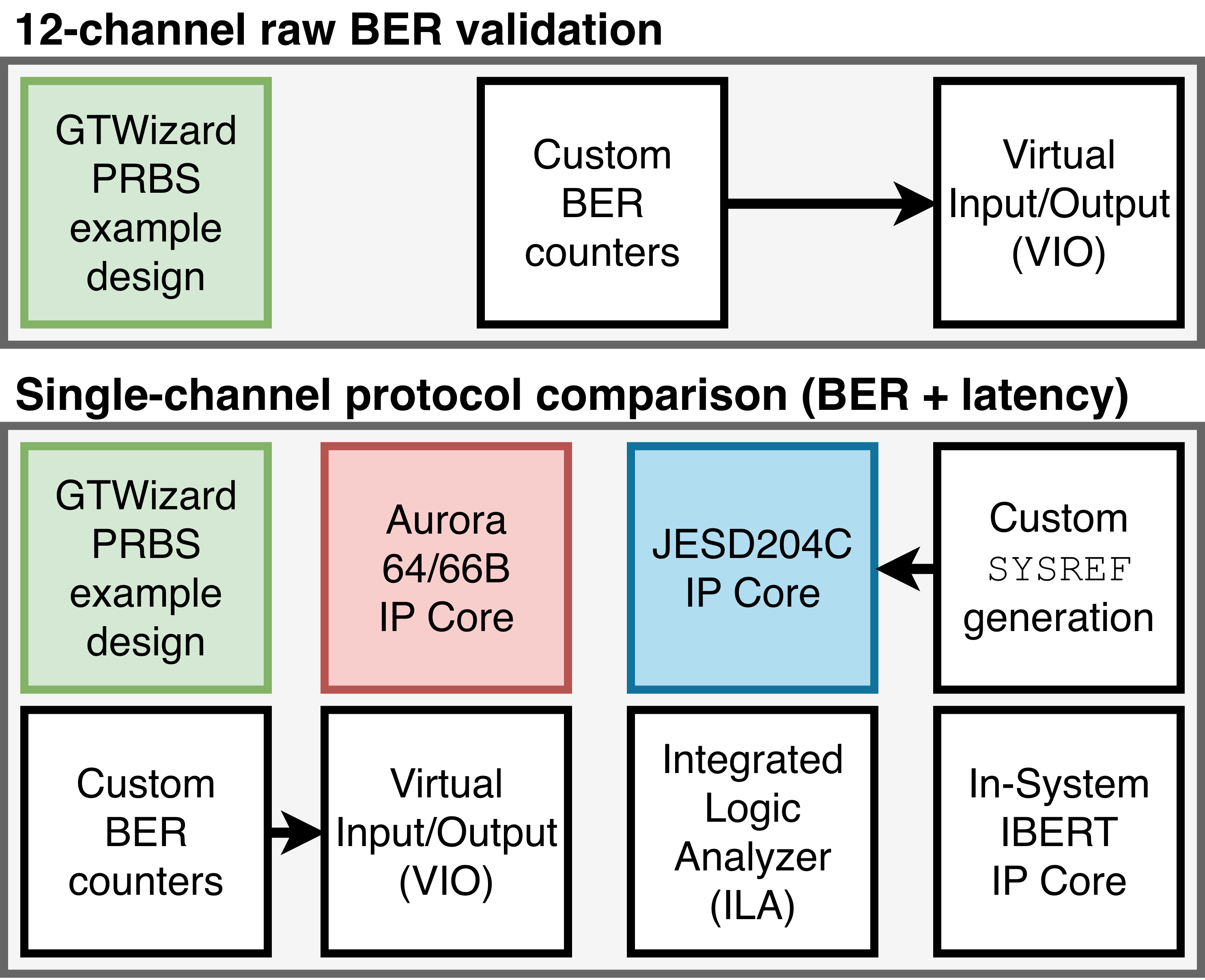}
    \caption{Firmware blocks implemented on the FastTXRX board for high-speed link characterization.}
    \label{fig:fasttxrx_fw}
\end{figure}

The FastTXRX board was developed to characterize the high-speed optical link technologies targeted by the CTPb design. The board is built around an Artix UltraScale+ FPGA (XCAUP10), which provides 12 GTH transceivers, and two Samtec FireFly ECUO 14G x12 modules, one housing 12 transmitters and the other 12 receivers. To cope with the signal integrity requirements imposed by the high-speed electrical traces between the FireFly connectors and the FPGA, the board uses ISOLA I-Tera MT-40 substrate, which provides a stable dielectric constant and dissipation factor over a wide temperature range and up to 10~GHz. Routing the 12 differential TX/RX pairs within a compact, 12-layer PCB stack-up required rounded serpentine matched-length routing to avoid impedance discontinuities and reflections; an external PLL-based clock source, configurable for different line rates, provides further flexibility for characterizing multiple protocols on the same hardware.

\begin{figure}[t]
    \centering
    \includegraphics[width=1\columnwidth]{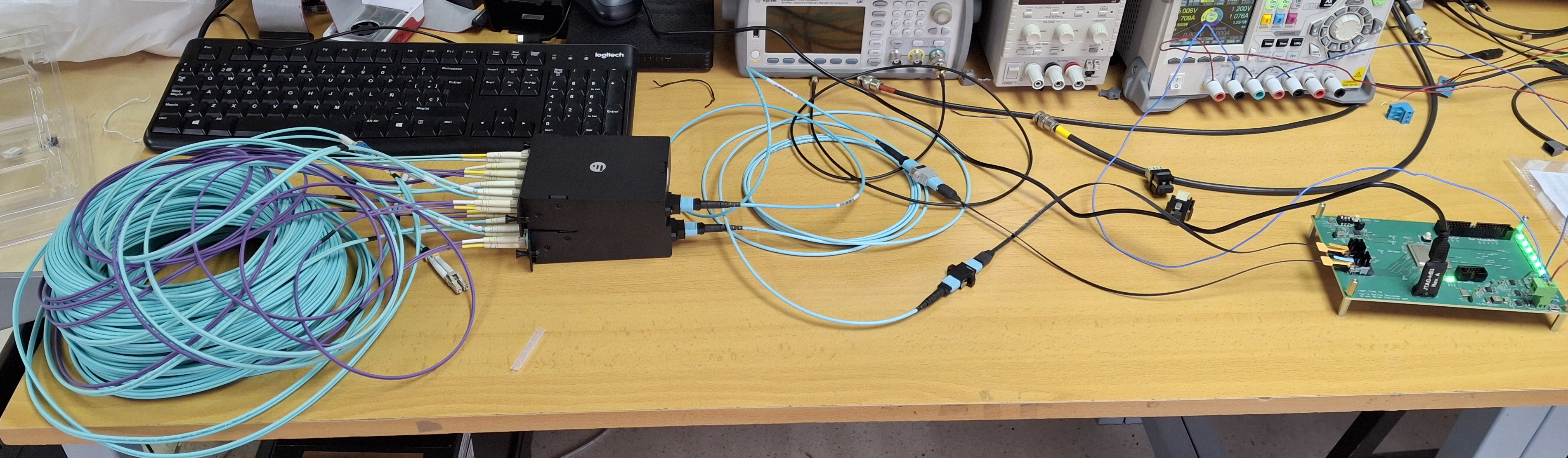}
    \caption{Test setup for high-speed link characterization. 
    The FastTXRX board is visible on the right. The two breakout 
    boxes split the MTP cables into individual LC-LC fiber 
    segments of different lengths.}
    \label{fig:high-speed}
\end{figure}

The tests were carried out by creating a loopback configuration between the transmitters and receivers (see firmware blocks in Fig.~\ref{fig:fasttxrx_fw} and setup in Fig.~\ref{fig:high-speed}). Initial results reported in~\cite{Pérez-Aguilera_2026} demonstrated robust operation using raw data with BER below $10^{-13}$ over a 3~m optical fiber cable, with all 12 GTH channels operating simultaneously using a PRBS generator embedded in the AMD/Xilinx transceiver IP example design~\cite{AMD_PG182}, validating the signal integrity of the 12 parallel high-speed lines. Further tests were conducted on a single channel to characterize the performance limits of the link using different fiber lengths, multiple optical connectors, and the Aurora~\cite{AMD_UG074} and JESD204C~\cite{AMD_UG242} protocols implemented through Xilinx/AMD IP cores.

The Aurora core was configured with its standard RX elastic buffer active. Although the loopback testbench shares a common reference clock between the transmitter and receiver, the real FEB-CTPb link does not; thus, retaining the elastic buffer keeps the measurement representative of the final configuration. The JESD204C link was configured at a 10.3125~Gbps line rate with 64b/66b encoding, CRC-12, no forward error correction, and Subclass~1 operation, using reference clocks of 156.25~MHz (free-running and transceiver reference) and a QPLL clock of 5156.25~MHz; the SYSREF signal required for Subclass~1 deterministic latency was generated by a custom RTL module, in the absence of a WR reference on this board. The optical power link budget was estimated considering a fiber attenuation of 3.5~dB/km at 850~nm for optical multimode 3 (OM3) fiber and a connector insertion loss of 0.75~dB per connector. The worst-case optical loss budget evaluated during the tests amounts to 6.315~dB. The maximum reach imposed by modal dispersion at 10~Gbps, assuming an effective modal bandwidth of $\text{2000~MHz}\cdot\text{km}$ for OM3 fiber at 850~nm, is estimated at 290~m.

Performance measurements were taken from the FPGA using the In-System IBERT Xilinx/AMD IP core~\cite{AMD_UG246} and custom link latency and error counters. The minimum test duration required to achieve a confidence level $C$ at a given BER target and data rate $R$ was calculated as:

\begin{equation}
    T = \frac{-\ln(1-C)}{BER \cdot R}
\end{equation}

\subsection{CNN Inference Testbench}
\label{subsec:AXKU040}
The CNN inference testbench is built around an Alinx AXKU040 evaluation board, which hosts an AMD Kintex UltraScale XCKU040 FPGA. This platform was selected as a cost-effective development environment prior to committing to the XCKU115 of the final prototype, while remaining within the same AMD UltraScale device family to ensure design portability. The model under validation is a 2D convolutional neural network operating on the amplitude-aware FEB-level trigger representation briefly described in Section~\ref{subsec:SysReqs}, selected for its favorable balance between classification performance and hardware resource footprint. The floating-point model comprises 3,962 trainable parameters and achieves a classification accuracy of 87.13\% and an area under the ROC curve (AUC) of 0.9363 on the validation set, prior to quantization and hardware synthesis.

The model implements a binary classifier (genuine cosmic-ray events vs. NSB) through a six-stage pipeline: (1) an input processing stage that unpacks the AXI4-Stream data, applies a fused batch normalization, and performs the \textit{NeighborGather} operation described below; (2) a graph-based Conv2D layer with eight output feature maps and ReLU activation, operating over the $K=7$ hexagonal neighbors of each of the $L=163$ FEB inputs; (3) a Global Average Pooling stage with a second fused batch normalization; (4)-(5) two fully-connected layers with ReLU activation (8$\rightarrow$64 and 64$\rightarrow$32); and (6) a final linear fully-connected output layer (32$\rightarrow$2) producing the two classification logits. The model was implemented in FPGA firmware using a custom Vitis HLS workflow based on a task-level \texttt{DATAFLOW} architecture, without resorting to hls4ml, as the custom layers required to handle the hexagonal camera geometry are not supported by general-purpose HLS synthesis frameworks; the resulting HLS-generated IP core is integrated as a block within the Vivado block design.

Following functional verification via bit-accurate C-simulation against the floating-point reference, the weights and activations were quantized to fixed-point arithmetic using \texttt{ap\_fixed} types ranging from 10 to 23 bits depending on the parameter (feature maps, weights, and accumulators). Comparing the softmax-normalized output probability computed offline from the floating-point Python model against the fixed-point C-simulation output confirms that the quantized predictions remain within a 5\% tolerance of the floating-point reference across the full output range, validating that the resulting numerical precision loss has negligible impact on model predictions before proceeding to C/register-transfer level (RTL) co-simulation and full synthesis.

Hardware validation was performed by integrating a System Integrated Logic Analyzer (ILA) into the Vivado block design to monitor the AXI4-Stream handshaking signals at both the input and output interfaces of the CNN IP core. Test stimuli are generated by a dedicated VHDL RTL traffic generator, implemented independently of the HLS-based CNN core, which streams 100 consecutive events with a fixed inter-frame gap of 7 clock cycles, corresponding to an initiation interval of 170 cycles for an event length of $L=163$ FEB inputs. The ILA captures are exported to comma-separated values (CSV) files and processed offline with Python to extract pipeline latency and sustained throughput from the \texttt{TVALID} and \texttt{TREADY} signal transitions.

\subsection{System Demonstrator}
\label{subsec:Demonstrator}

To validate the complete trigger data path under realistic conditions prior to fabricating the 1/3-camera prototype, a system-level demonstrator is being developed by integrating the FastTXRX board and the Alinx AXKU040. In this setup, the FastTXRX board handles optical link reception from real FEBs and forwards the L1 data to the Alinx AXKU040, which executes the L2 trigger algorithm and returns the trigger decision to the FastTXRX for retransmission to the FEBs. This division of roles mirrors the functional split of the final prototype, with the FastTXRX acting as the front-end optical interface and the AXKU040 providing the processing resources for the L2 algorithm.

A key challenge in this setup is timing synchronization: neither testbench currently supports a full WR link, though for different reasons. The FastTXRX board lacks both the dedicated oscillator hardware for a WR node and an SFP port to which the WR switch could be connected. The AXKU040 evaluation board does provide an SFP+ interface, but a pin-routing limitation on that interface prevents the WRPC from recognizing the link as active, regardless of firmware configuration. To address the FastTXRX limitation while keeping the demonstrator cost and complexity below that of the full prototype, a revised version of the board is being finalized that would integrate the dedicated oscillator subsystem required for WR node operation and a dedicated SFP+ port, together with a sufficient number of high-speed optical interfaces to connect to a small set of real FEBs. This would allow the complete trigger data path (from optically received FEB data through L2 processing to synchronized trigger return) to be validated under realistic conditions before committing to the full 1/3-camera prototype fabrication.

No White Rabbit synchronization performance results are therefore reported in this work; this capability will be exercised once the revised FastTXRX board and the 1/3-camera prototype are available. The adoption of WR for the CTPb is nonetheless a well-established design choice, consistent with its use as the timing reference across the existing LST array through the Unified Clock distribution Trigger time-Stamping (UCTS) node~\cite{TEJEDOR2022166058}.

\section{Results}
\label{sec:Results}

This section presents the experimental results obtained from the two validation testbenches described in Section~\ref{sec:Testbenches}. High-speed link performance is evaluated across the three candidate protocols under test. CNN hardware performance is characterized in terms of latency, throughput, resource utilization, and power consumption on the target FPGA.

\subsection{High-Speed Link Performance}
\label{subsec:HighSpeedPerf}

\begin{figure}[t]
    \centering
    \includegraphics[width=1\columnwidth]{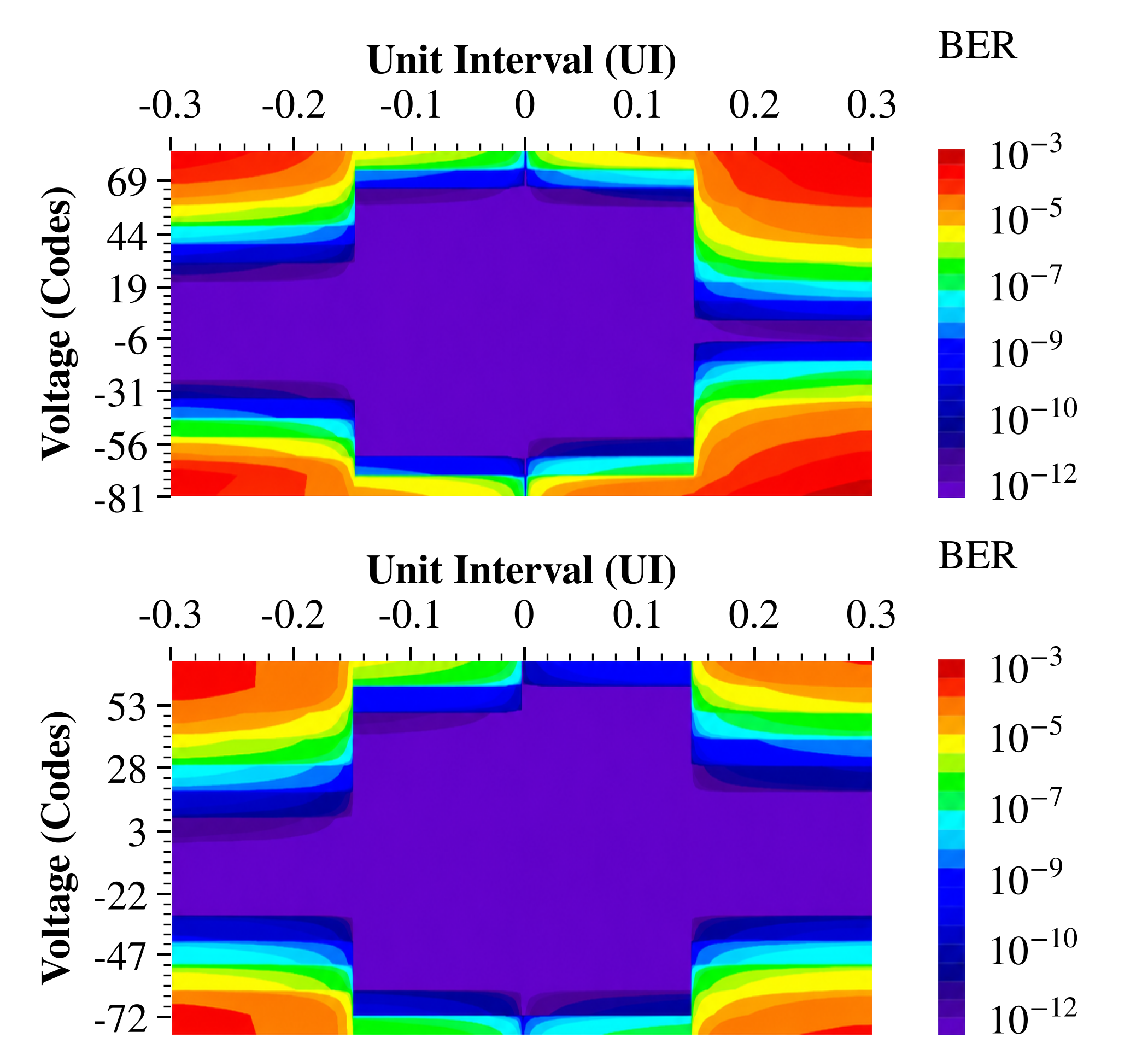}
    \caption{Eye diagrams obtained for raw data at 10.3125~Gbps. Top: best case (2~m, two connectors). Bottom: worst case (three 30~m segments, two breakout boxes, four connectors). Color contours represent decreasing BER from the eye center outward (innermost: highest BER; outermost: $10^{-12}$).}
    \label{fig:BEReyes}
\end{figure}

\begin{table}[b]
    \centering
    \caption{JESD204C Latency Measurements Across Fiber Configurations at 10.3125~Gbps, Subclass~1.}
    \label{tab:jesd_latency}
    \begin{tabular}{|c|c|c|}
        \hline
        Fiber path & Buffer level (clk) & BER ($>$99\% conf.) \\
        \hline
        2~m (best case)   & 3  & $\leq 10^{-13}$ \\
        32~m              & 14 & $\leq 10^{-13}$ \\
        62~m              & 22 & $\leq 10^{-13}$ \\
        92~m (worst case) & 31 & $\leq 10^{-13}$ \\
        \hline
    \end{tabular}
\end{table}

Signal integrity was first characterized using the In-System IBERT tool to obtain eye diagrams over raw data at a BER~$\leq 10^{-12}$. Fig.~\ref{fig:BEReyes} shows the best-case and worst-case scenarios evaluated. The best case consists of a 2~m MTP fiber cable and two connectors between transmitter and receiver. The worst case comprises three 30~m fiber cable segments, two breakout boxes, and four connectors. An additional test with a 300~m fiber coil was performed, but the minimum achievable BER in that configuration was $10^{-10}$, limited by the modal dispersion of OM3 fiber at this distance and data rate.

Protocol BER and latency tests were subsequently performed using the same hardware setup. Both Aurora 64b/66b and JESD204C were configured at a line rate of 10.3125~Gbps with 64B/66B encoding and no Forward Error Correction. For JESD204C, Subclass~1 was selected to achieve deterministic latency, which required generating a \texttt{SYSREF} signal synchronous to both the transmitter and receiver cores. No errors were observed in any of the test periods exceeding one hour at BER~$\leq 10^{-13}$, with the exception of the 300~m coil configuration. Aurora exhibited latency uncertainties of up to two clock cycles (12.8~ns at 10.3125~Gbps), consistent with its non-deterministic lane alignment mechanism. JESD204C showed no latency variation across any of the test configurations, confirming its deterministic behavior.

The buffer level increases monotonically with fiber length, as shown in Table~\ref{tab:jesd_latency}, reflecting the additional propagation delay, while the ILA-measured pipeline latency remains constant at 6~clock cycles across all configurations, confirming the deterministic behavior of the JESD204C implementation.

\subsection{CNN Hardware Performance}
\label{subsec:CNNPerf}
The 2D CNN was successfully implemented and validated on the Alinx AXKU040 board. Pipeline latency, measured via the System ILA by monitoring the \texttt{TVALID} and \texttt{TREADY} handshaking signals at the input and output AXI4-Stream interfaces, alternates deterministically between 630 and 634 clock cycles. This four-cycle alternation is an expected consequence of the ping-pong (PIPO) buffer introduced in the input processing stage to enable the \texttt{DATAFLOW} pipeline. The \textit{NeighborGather} operation, which constructs the input tensor by collecting, for each of the $L=163$ FEB inputs, the values of its $K=7$ hexagonal neighbors using a precomputed index map encoding the hexagonal pixel geometry, requires non-sequential memory access patterns that are incompatible with a standard streaming pipeline. The PIPO buffer decouples the input gathering stage from the convolutional pipeline by storing the full $L \times K \times C_{\text{IN}}$ tensor before processing begins, at the cost of the observed four-cycle latency alternation between consecutive events. At 330~MHz, this corresponds to two discrete, deterministic latency values of 1.91~$\mu$s and 1.92~$\mu$s, alternating strictly between consecutive events. The sustained throughput, determined by the fixed inter-frame gap of 7 clock cycles imposed by the traffic generator to ensure PIPO buffer bank exchange completes between consecutive events and the event length of $L=163$ FEB inputs (Initiation Interval, II~=~170 cycles), is 1.94~Mevents/s. The implications of this figure with respect to the camera-wide throughput target are discussed in Section~\ref{subsec:CNNdiscussion}.

\begin{table}[b]
    \centering
    \caption{Hardware Resource Utilization on XCKU040}
    \label{tab:resource_utilization}
    \begin{tabular}{|l|c|c|c|c|}
        \hline
        Layer & LUT (\%) & FF (\%) & BRAM (\%) & DSP (\%) \\
        \hline
        Input proc.  & 1273 (0.5) & 1568 (0.3) & 73.5 (12.2) & 20 (1.0) \\
        Conv2D       & 9901 (4.1) & 7743 (1.6) & 2.5 (0.4)   & 1072 (55.8) \\
        Pool. \& BN  & 956 (0.4)  & 1394 (0.3) & 1.0 (0.2)   & 9 (0.5) \\
        Dense        & 2328 (1.0) & 6997 (1.4) & 0 ($<$0.1)  & 104 (5.4) \\
        Others       & 1662 (0.7) & 2762 (0.6) & 0 ($<$0.1)  & 0 ($<$0.1) \\
        TOTAL        & 16120 (6.7) & 20464 (4.2) & 77 (12.8) & 1205 (62.8) \\
        \hline
    \end{tabular}
\end{table}

Resource utilization on the XCKU040 is summarized in Table~\ref{tab:resource_utilization}. The convolutional stage dominates both logic and DSP consumption, requiring 1072 DSP slices (55.8\%) for the fully unrolled spatial kernel, while the input processing stage accounts for the largest share of block random access memory (BRAM) usage (73.5 blocks, 12.2\%) due to the ping-pong buffer storing the full $L \times K \times C_{\text{IN}}$ input tensor (Section~\ref{subsec:AXKU040}). Overall resource utilization remains moderate, with total look-up table (LUT) and flip-flop (FF) occupancy below 7\% and 5\% respectively.

Power consumption, estimated with the Vivado power analysis tool, totals 5.348~W, of which 0.523~W corresponds to static dissipation and 4.825~W to dynamic consumption. The CNN IP core accounts for 3.846~W of the dynamic contribution, dominated by the convolutional stage (2.428~W) and the input processing engine (0.660~W). In the continuous pipeline regime, this yields an energy efficiency of 1.982~$\mu$J per inference, computed as the ratio of the core power to the sustained throughput.

\section{Discussion}
\label{sec:Discussion}
The results presented in the previous section are interpreted here in the broader context of the CTPb prototype design, examining the implications for protocol selection, algorithm scalability, and overall system readiness.

\subsection{Link Protocol Trade-offs}
\label{subsec:ProtocolTradeOff}

Signal integrity measurements demonstrate that the chosen optical link technology is adequate for the required line rates, remaining robust across the range of fiber lengths and connector configurations representative of the final installation, as shown by the eye diagrams in Fig.~\ref{fig:BEReyes}. In the final system, the fiber runs between the FEBs and the CTPb are expected to span only a few meters, well within the validated range.

Among the protocols evaluated, JESD204C is identified as the preferred candidate for the CTPb optical links. Both Aurora 64b/66b and JESD204C meet the BER requirements to a comparable degree, so bit error rate is not the deciding factor between them; the decisive criterion is instead latency determinism. The AdvCam trigger chain requires every camera-wide FEB-to-CTPb link to operate with a fixed, repeatable latency, since the timestamp assigned to each trigger at the CTPb must consistently correspond to the timestamp recorded at the originating FEB, both disciplined by the same White Rabbit reference. Aurora's RX elastic buffer, which absorbs frequency differences between the transmitter and receiver clock domains by inserting or dropping clock correction sequences to keep its occupancy within configured bounds~\cite{AMD_UG074}, introduces a latency uncertainty of up to two clock cycles (12.8~ns at 10.3125~Gbps) each time this correction occurs. This variability, rather than its absolute magnitude, disqualifies Aurora for this application: a link whose latency can shift between consecutive frames would misalign the trigger timestamp relative to the FEB, regardless of how small that shift is. JESD204C, by contrast, provides deterministic latency by design; the measurements reported in Table~\ref{tab:jesd_latency} confirm that this determinism is maintained across all tested fiber configurations.

The main drawback of JESD204C is the complexity of its deployment in an FPGA-to-FPGA context, as the protocol was originally designed for ADC and DAC interfaces rather than general-purpose inter-FPGA communication. The strict timing and clocking constraints imposed by Subclass~1 operation, in particular the requirement for a synchronous \texttt{SYSREF} signal, add significant implementation overhead compared to Aurora. Critically, this signal cannot be conveyed over the JESD204C data link itself and must be distributed independently to each end of the FEB-CTPb connection. In the AdvCam architecture, both the FEB and the CTPb implement a WR node, including the one described in Section~\ref{subsec:WRNode} for the CTPb, providing the common time reference from which the synchronous \texttt{SYSREF} pulse is locally generated at each end without requiring a dedicated distribution network for this purpose. Nevertheless, the deterministic latency guarantee justifies this complexity for the CTPb application.

\subsection{CNN-based L2 Trigger Feasibility and Scalability}
\label{subsec:CNNdiscussion}
The custom HLS implementation presented in this work addresses a structural limitation of the previous hls4ml-based approach~\cite{Pérez-Aguilera_2026}: hls4ml does not support the \textit{NeighborGather} layer required to handle the hexagonal geometry of the AdvCam focal plane, forcing general-purpose HLS frameworks to resample onto a rectangular grid at the cost of geometric distortion (Section~\ref{subsec:MLforTrigger}), whereas the implementation presented here operates natively on the hexagonal lattice. The full optimization strategy, including quantization, is specified in Section~\ref{subsec:AXKU040}. The custom \texttt{DATAFLOW} pipeline presented here achieves a deterministic end-to-end latency of 630--634 clock cycles ($\sim$1.9~$\mu$s at 330~MHz), while sustaining a throughput of one inference every 170 cycles ($\sim$515~ns), corresponding to 1.94~Mevents/s in single-core operation. These two metrics are independent: latency reflects the pipeline depth, while throughput is governed by the initiation interval and benefits from the full event-level parallelism of the \texttt{DATAFLOW} architecture.

Although testbench throughput of 1.94~Mevents/s is below the 20~MHz camera-wide target, two complementary scaling mechanisms provide a clear path to meeting this requirement. First, the three-FPGA segmentation architecture of the CTPb reduces the number of FEB inputs processed per device from $L=163$ to $L\approx55$, tripling the effective throughput per core to $\sim5.82$~Mevents/s without any additional logic. Second, the sequential pixel-level processing of the current implementation, which handles one pixel per clock cycle and thus has its initiation interval directly governed by $L$, can be accelerated by processing multiple pixels in parallel within the same pipeline. This pixel-level unrolling reduces the II proportionally but increases DSP utilization accordingly. The current design already occupies 62.8\% of the DSPs on the XCKU040, leaving insufficient margin for this optimization on that device. The XCKU115 of the final prototype, with its substantially larger DSP count, provides the necessary headroom. Preliminary studies indicate that the combination of both mechanisms is sufficient to exceed the 20~MHz target for several model variants, and the selection of the optimal configuration for the final deployment is the subject of ongoing work.

\subsection{Prototype outlook}
\label{subsec:PrototypeStatus}

\begin{figure}[t]
    \centering
    \includegraphics[width=\columnwidth]{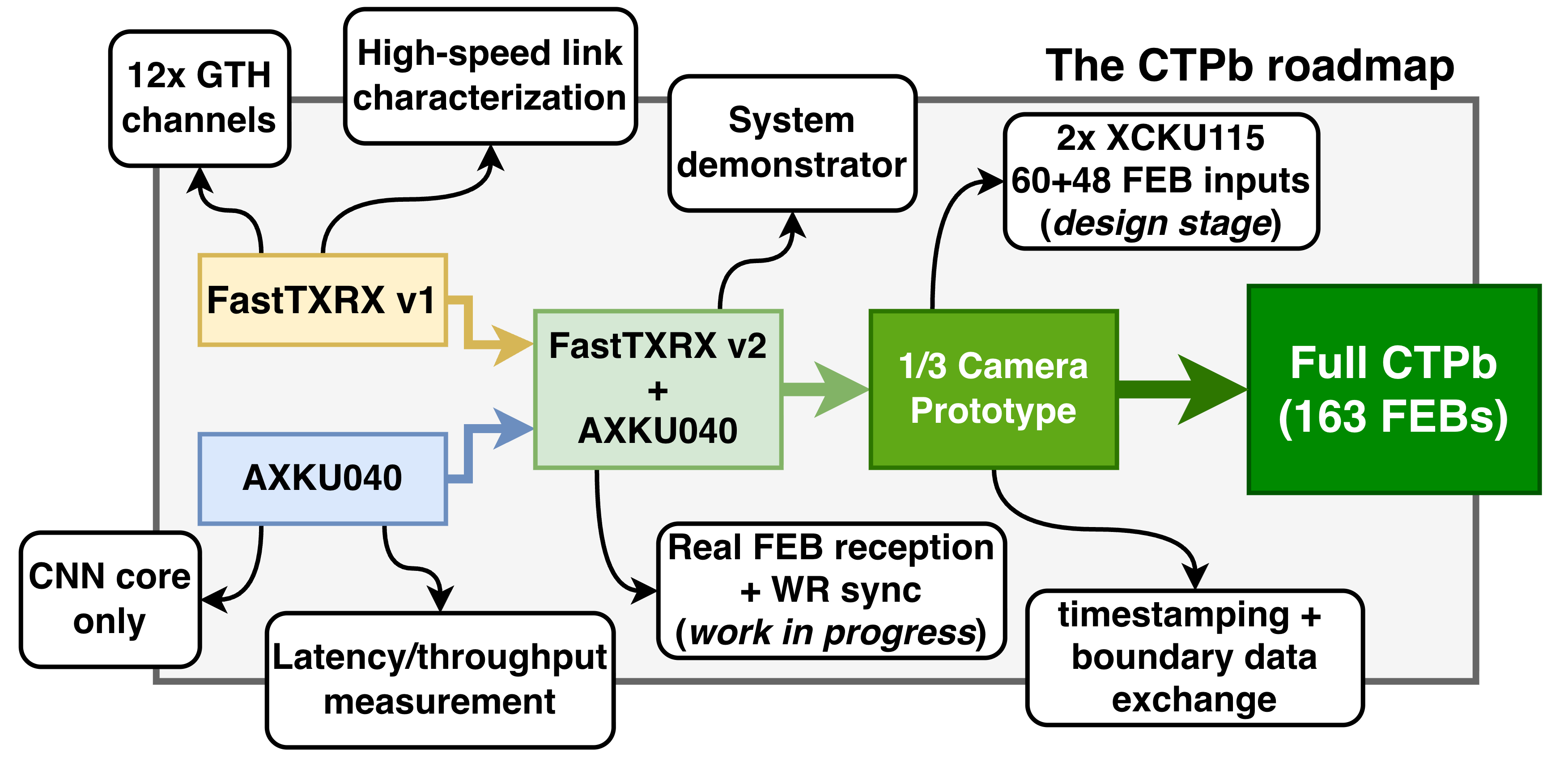}
    \caption{Validation roadmap towards the full CTPb, showing the scope and current status of each step.}
    \label{fig:roadmap}
\end{figure}

While the two testbenches validate the core technology choices underlying the prototype design and support the decision to proceed with PCB layout and fabrication, several open items remain before the prototype itself can be fully validated, with some carrying dependencies that shape the validation sequence. Fig.~\ref{fig:roadmap} summarizes this validation path, from the two isolated testbenches presented in Section~\ref{sec:Testbenches} through the system demonstrator and the 1/3-camera prototype to the final four-FPGA CTPb.

On the hardware side, the immediate next steps are the completion of the electrical schematics and PCB layout, followed by signal integrity and thermal simulations prior to manufacturing, independently of the system demonstrator. The complete trigger data path, however, depends on the demonstrator first operating under realistic timing conditions: since the current FastTXRX board lacks the dedicated hardware for a full WR node, a revised demonstrator board is being finalized as an intermediate step, with the electrical redesign already complete and PCB component placement ongoing. Integrating the new oscillator hardware required power-supply noise isolation via cascaded LDOs and ferrite beads, routing of the new SFP+ traces to avoid crossing the existing FireFly lines, and resizing several existing voltage regulators to accommodate the additional components, making this upgrade a gating item for end-to-end validation with real FEB data.

The prototype architecture is designed to be directly scalable to the full CTPb, with the two-FPGA design replicating the functional split of the final system. The revised FastTXRX board and system demonstrator (Section~\ref{subsec:Demonstrator}) will provide a first validation of real FEB reception and GTH-based inter-device communication, though full confirmation at sector scale, including FPGA co-location on a single PCB and the on-board inter-FPGA link, still requires the prototype hardware once fabricated. The selection of the optimal CNN model variant and parallelization strategy, building on Section~\ref{subsec:CNNdiscussion}, remains the subject of ongoing work.

\section{Conclusions}
\label{sec:conclusion}

This paper presents the design of a 1/3-camera prototype of the Central Trigger Processor board for the CTAO LST Advanced Camera, conceived as an intermediate validation step towards the full four-FPGA CTPb system. The prototype covers one complete camera sector, replicating the functional architecture of the final design that includes parallel L1 data reception, CNN-based L2 trigger processing, White Rabbit timing, and stereoscopic trigger logic. It has been validated through two dedicated testbenches targeting its two key technologies independently.

High-speed optical link performance has been characterized using Samtec FireFly ECUO-X12 modules at 10.3125~Gbps, demonstrating BER below $10^{-13}$ over fiber lengths representative of the final installation under raw, Aurora 64b/66b, and JESD204C protocols. Among these, JESD204C is identified as the preferred candidate for the CTPb due to its deterministic latency, confirmed across all tested fiber configurations.

The CNN-based L2 trigger algorithm has been successfully implemented on an AMD Kintex UltraScale XCKU040 FPGA using a custom Vitis HLS \texttt{DATAFLOW} architecture, achieving a deterministic pipeline latency of 1.91--1.92~$\mu$s, a sustained throughput of 1.94~Mevents/s, and an energy efficiency of 1.982~$\mu$J per inference. The combination of the three-FPGA segmentation architecture of the final CTPb and pixel-level parallelization on the XCKU115 provides a clear scaling path towards the 20~MHz camera-wide throughput target, with ongoing work focused on identifying the optimal model variant and parallelization configuration for the final deployment.

The next steps towards full system validation, including PCB fabrication and demonstrator-based end-to-end testing, are discussed in Section~\ref{subsec:PrototypeStatus}. Together, these milestones will establish the technical foundation for the full CTPb system and its integration into the AdvCam trigger chain, bringing real-time CNN-based cosmic-ray event discrimination within reach for the next generation of Cherenkov telescopes.

\bibliographystyle{IEEEtran}
\bibliography{references}

\end{document}